\documentclass[letterpaper,american,english,reprint, pra]{revtex4-2}
\usepackage[T1]{fontenc}
\usepackage[utf8]{inputenc}
\usepackage{color}
\usepackage{colortbl}
\usepackage{babel}
\usepackage{float}
\usepackage{mathtools}
\usepackage{amsmath}
\usepackage{amssymb}
\usepackage{stackrel}
\usepackage{graphicx}
\usepackage{xargs}[2008/03/08]
\usepackage[pdfusetitle,
 bookmarks=true,bookmarksnumbered=false,bookmarksopen=false,
 breaklinks=false,pdfborder={0 0 1},backref=false,colorlinks=true]
 {hyperref}

\makeatletter

\providecommand{\tabularnewline}{\\}
\floatstyle{ruled}
\newfloat{algorithm}{H}{loa}
\providecommand{\algorithmname}{Algorithm}
\floatname{algorithm}{\protect\algorithmname}

\usepackage{color}
\usepackage{babel}
\usepackage{xargs}[2008/03/08]
\usepackage[justification=raggedright]{caption}
\usepackage{ragged2e}
\DeclareCaptionJustification{justified}{\justifying}
\ifdefined\showcaptionsetup
 \PassOptionsToPackage{caption=false}{subfig}
\fi
\usepackage{subfig}
\makeatother

\addto\captionsamerican{\renewcommand{\algorithmname}{Algorithm}}

\begin{document}
\title{Dynamical decoupling for quantum metrology with periodically driven
Hamiltonians}
\author{Qifei Wei$^{1}$}
\author{Haorui Chen$^{1}$}
\author{Shengshi Pang$^{1,2}$}
\email{pangshsh@mail.sysu.edu.cn}

\affiliation{$^{1}$School of Physics, Sun Yat-sen University, Guangzhou, Guangdong
510275, China}
\affiliation{$^{2}$Hefei National Laboratory, Hefei 230088, China}
\begin{abstract}
Quantum metrology exploits quantum resources to achieve measurement
precision beyond classical scaling, but this advantage is often compromised
by environmental decoherence. While dynamical decoupling is a powerful
tool for eliminating non-Markovian noise, it has a fundamental conflict:
the decoupling pulses often average out the parameter-dependent system
Hamiltonian along with the noise, effectively erasing the signal to
be measured. To overcome this trade-off, we propose a periodic Hamiltonian
driving strategy in this work. By synchronizing the switching on and
off of the system Hamiltonian with the dynamical decoupling pulses,
this approach simultaneously preserves parameter encoding and suppresses
environmental noise. We theoretically prove that this binary \textquotedbl bang-bang\textquotedbl{}
modulation of the Hamiltonian is the optimal driving pattern, yielding
the highest possible estimation precision within the periodic framework.
Furthermore, we demonstrate that when integrated with optimal Hamiltonian
control, this strategy successfully restores the Heisenberg scaling
for estimation precision. The protocol is illustrated through some
examples, where the pulse sequences are optimized to reduce the experimental
complexity.
\end{abstract}
\maketitle
\global\long\def\tn{N}%
 
\global\long\def\rhoa{\rho_{\alpha}}%
 
\global\long\def\a{\alpha}%
 
\global\long\def\varofa{\left\langle \delta^{2}\widehat{\alpha}\right\rangle }%
 \newcommandx\fishera[1][usedefault, addprefix=\global, 1=\alpha]{F_{#1}}%
 \newcommandx\pd[1][usedefault, addprefix=\global, 1=]{\partial_{#1}}%
 \newcommandx\unitat[1][usedefault, addprefix=\global, 1=]{U^{#1}_{\alpha}\left(t\right)}%
 
\global\long\def\genatH{\widetilde{h}_{\alpha}\left(t\right)}%
 
\global\long\def\inistate{\left|\psi_{0}\right\rangle }%
 \newcommandx\hamia[1][usedefault, addprefix=\global, 1=\alpha]{H_{#1}}%
 \newcommandx\eigenmax[1][usedefault, addprefix=\global, 1=\max]{\lambda_{#1}}%
 \newcommandx\eigenmin[1][usedefault, addprefix=\global, 1=\min]{\lambda_{#1}}%
 \newcommandx\pulsek[2][usedefault, addprefix=\global, 1=, 2=]{U^{#2}_{#1}}%
 \newcommandx\dd[1][usedefault, addprefix=\global, 1=]{U\left(#1\right)}%
 \newcommandx\paulil[1][usedefault, addprefix=\global, 1=]{\sigma_{#1}}%
 \newcommandx\cs[1][usedefault, addprefix=\global, 1=]{S_{#1}}%
 \newcommandx\cb[1][usedefault, addprefix=\global, 1=]{B_{#1}}%
 \newcommandx\effh[1][usedefault, addprefix=\global, 1=\alpha]{\overline{H}_{#1}}%
 
\global\long\def\DD{D}%
 \newcommandx\palse[1][usedefault, addprefix=\global, 1=]{p_{#1}}%
 \newcommandx\swiseq[1][usedefault, addprefix=\global, 1=]{s_{#1}}%
 
\global\long\def\swiseqvec{\boldsymbol{s}}%
 \newcommandx\swiseqcons[1][usedefault, addprefix=\global, 1=]{\widetilde{s}_{#1}}%
 
\global\long\def\swiseqveccons{\widetilde{\boldsymbol{s}}}%
 \newcommandx\DDs[1][usedefault, addprefix=\global, 1=]{\boldsymbol{D}^{#1}}%
 \newcommandx\swiseqvecopt[1][usedefault, addprefix=\global, 1=]{\boldsymbol{s}^{#1}_{\mathrm{opt}}}%
 
\global\long\def\hamiS{H_{\mathrm{S}}}%
 
\global\long\def\hamiB{H_{\mathrm{B}}}%
 
\global\long\def\hamiSB{H_{\mathrm{SB}}}%
 
\global\long\def\hamiJ{H_{\mathrm{J}}}%
 
\global\long\def\hamiSBave{\overline{H}_{\mathrm{SB}}}%
 
\global\long\def\idenS{I_{\mathrm{S}}}%
 
\global\long\def\idenB{I_{\mathrm{B}}}%
 
\global\long\def\genat{h_{\alpha}\left(t\right)}%

\section{Introduction}

Precision measurement of unknown parameters is a vital task in physics
and many other fields. Quantum metrology \citep{fujiwara2003quantum,ballester2004estimation,giovannetti2006quantum,giovannetti2011advances,escher2011general,kolodynski2013efficient,vidrighin2014joint,pang2014quantum,liu2015quantum,sekatski2016dynamical,baumgratz2016quantum,szczykulska2016multiparameter,yuan2016sequential,liu2017quantum,liu2019quantum,albarelli2020perspective,gorecki2020optimal,zhou2021asymptotic,zhai2023controlenhanced,xia2023incompatible}
leverages non-classical resources such as entanglement and squeezing,
together with quantum control techniques, to estimate parameters in
quantum dynamics with enhanced precision. It has been applied in atomic
interferometers \citep{jacobson1995quantum}, atomic clocks \citep{andre2004stability,kessler2014heisenberglimited,borregaard2013nearheisenberglimited},
gravitational wave sensing \citep{schnabel2010quantum,theligoscientificcollaboration2011gravitational},
etc.

Quantum metrology generally involves four steps: preparation of the
initial states for the probe, parameter-dependent evolution, measurements
on the final states, and post-processing of the measurement results
to extract the parameter. The estimation precision can be improved
by initial state optimization, feedback control, and measurement optimization
at the first three steps and by using proper estimation strategies
at the final step, where the optimal measurement is the projective
measurement in the eigenbasis of the symmetric logarithmic derivative
operator associated with the parameter and the estimation strategy
can be the maximum likelihood estimation strategy with a large number
of trials \citep{braunstein1994statistical}.

Various quantum metrology strategies, such as the parallel and sequential
strategies, have been extensively studied \citep{giovannetti2006quantum,giovannetti2011advances,pang2014quantum,yuan2016sequential},
particularly in noiseless scenarios: the parallel strategy, with $N$
entangled probes evolving in parallel under parameter-dependent dynamics,
can achieve the Heisenberg scaling $O\left(N^{-2}\right)$ in the
estimation error with respect to the number of probes; the sequential
strategy, where a probe evolves for a time $t$ with parameter-dependent
dynamics, can reach the Heisenberg scaling $O\left(t^{-2}\right)$
with respect to the evolution time when the dynamics is governed by
a Hamiltonian with an unknown overall multiplicative factor. For the
sequential strategy with general parameter-dependent Hamiltonians,
achieving Heisenberg scaling requires Hamiltonian control to eliminate
the noncommutativity between the total Hamiltonian and its parameter
derivative \citep{pang2014quantum,yuan2015optimal}, where the total
Hamiltonian is the sum of the initial Hamiltonian of the system and
the control Hamiltonian. Furthermore, in quantum metrology with time-dependent
Hamiltonians, optimal Hamiltonian control can enable the estimation
precision to exceed the Heisenberg scaling \citep{pang2017optimal}.

In practical applications, the disturbance from the environment is
inevitable and usually degrades the estimation precision to the classical
scaling \citep{fujiwara2008fibre,demkowicz-dobrzanski2012elusive,jeske2014quantum,demkowicz-dobrzanski2014using}.
Quantum error correction code has been introduced into quantum metrology
and demonstrated that it can recover the Heisenberg scaling \citep{kessler2014quantum,sekatski2017quantum,zhou2018achieving,gorecki2020optimal}.
However, quantum error correction may also suppress the component
of the parameter-dependent system Hamiltonian parallel with the noise
operators, preventing the unknown parameter from being encoded into
the probe \citep{zhou2018achieving}.

If the noise from the environment is non-Markovian, another quantum
control approach, known as dynamical decoupling, can also suppress
the effect of noise on the system. Dynamical decoupling exploits the
temporal correlation of non-Markovian noise to effectively eliminate
the interaction between the system and the environment \citep{khodjasteh2005faulttolerant,facchi2005control,khodjasteh2007performance,ajoy2011optimal,lidar2013quantum,tan2013enhancement,lidar2014review,mahmud2014dynamically,dong2016reviving,yuan2022preserving}
and has been widely applied in quantum simulation \citep{frydrych2014constructing,wocjan2002simulating},
quantum memory \citep{stollsteimer2001suppression,paz-silva2016dynamical},
quantum metrology \citep{dong2016reviving,sekatski2016dynamical}
and so on. Bang-bang periodic decoupling is an ideal dynamical decoupling
scheme with infinitesimal pulse duration and infinitely strong pulses,
which suppresses noise to the first order of time \citep{viola1998dynamical,viola1999dynamical,viola1999universal,rotteler2006equivalence}.
However, in this scenario, the number of pulses required to eliminate
arbitrary non-Markovian noise increases exponentially with the number
of particles involved in the system, which is inefficient for systems
with many particles. In practice, for certain cases, e.g., when the
environment is coupled only to neighboring particles, the required
number of pulses can be significantly reduced \citep{stollsteimer2001suppression,rotteler2006equivalence}.
To address more realistic scenarios, advanced dynamical decoupling
schemes have been developed, including those with bounded-strength
pulses \citep{viola2003robust,pasini2008optimization,khodjasteh2009dynamical,khodjasteh2009dynamically,uhrig2010efficient,wang2011protection}
and targeting at higher-order noise \citep{viola1999dynamical,khodjasteh2005faulttolerant,uhrig2007keeping,khodjasteh2007performance,uhrig2009concatenated}.
We refer the readers to Ref. \citep{lidar2014review,lidar2013quantum}
for review of the progress in quantum dynamical decoupling.

Experimentally, dynamical decoupling has been widely implemented in
a variety of quantum platforms, including NV centers in diamond \citep{macquarrie2015continuous},
trapped-ion systems \citep{biercuk2009experimental}, and superconducting
quantum circuits \citep{ezzell2023dynamical}. The maturity of dynamical-decoupling
techniques in these systems has enabled significant advances in quantum
computing \citep{ezzell2023dynamical}, quantum metrology \citep{choi2020robust,meinel2021heterodyne},
and quantum control \citep{boyers2020exploring,geier2021floquet}.

Similar to quantum error correction codes \citep{ozeri2013heisenberg,dur2014improved,kessler2014quantum,unden2016quantum,sekatski2017quantum,zhou2018achieving},
while dynamical decoupling can average out the unwanted interaction
between the system and the environment, it may also average out partial
or even entire system Hamiltonian, thereby reducing the effective
encoding of the unknown parameter into the system, or even completely
erasing the parameter information so that the parameter becomes inestimable.
Therefore, a pressing problem is how to ensure that the parameter
is properly encoded into the probe and can be estimated with the highest
possible precision in quantum metrology schemes based on dynamical
decoupling.

In this work, we propose a periodic Hamiltonian driving strategy to
address the intrinsic conflict between noise suppression and parameter
encoding. This strategy controls the timing that the parameter-dependent
Hamiltonian acts on the probe, e.g., periodically switching on and
off a magnetic field on a spin-$\frac{1}{2}$ particle, thereby circumventing
the problem that the system Hamiltonian is averaged out by the dynamical
decoupling pulses. To attain Heisenberg scaling for any parameter-dependent
Hamiltonian, we further introduce Hamiltonian control on the system.
Within the framework of periodic Hamiltonian driving, we demonstrate
that the proposed scheme achieves the highest estimation precision
and provide a fast search algorithm. Finally, three examples are presented
to illustrate the result and further demonstrate that the scheme can
reduce the number of required switching operations, thereby lowering
the experimental complexity.

\section{Background}

This section introduces the basic concepts of quantum metrology and
the Hamiltonian control scheme, and outlines the basic principles
of bang-bang periodic decoupling.

\subsection{Quantum metrology}

Suppose there are $v$ identical copies of a quantum state $\rhoa$
that depends on an unknown parameter $\a$ which is to be estimated.
We apply quantum measurements on each copy and obtain a set of measurement
outcomes. An estimation strategy is then applied to these measurement
outcomes to infer the unknown parameter $\alpha$, and the lower bound
on the variance of an unbiased or locally unbiased estimator, the
well known quantum Cramér-Rao bound, is determined by the quantum
Fisher information $\fishera$ \citep{braunstein1994statistical},
\begin{equation}
\varofa\geq\frac{1}{v\fishera},\label{eq:IIA1}
\end{equation}
where ``$\geq$'' represents the matrix semi-definite positivity
and
\begin{equation}
\varofa\coloneqq\mathbb{E}\left[\left(\widehat{\a}-\a\right)^{2}\right].
\end{equation}
The quantum Fisher information is given by
\begin{equation}
\fishera=\mathrm{Tr}\left(\rhoa L^{2}_{\a}\right),\label{eq:qme-2}
\end{equation}
where $L_{\a}$ is the symmetric logarithm derivative (SLD) of $\rhoa$
defined by
\begin{equation}
2\pd[\a]\rhoa=\rhoa L_{\a}+L_{\a}\rhoa.\label{eq:qme-3}
\end{equation}
The quantum Cramér-Rao bound can be asymptotically saturated by the
measurement in the eigenbasis of the SLD operator and the maximum
likelihood estimation strategy when $v$ is sufficiently large.

An unknown parameter in a quantum state is usually encoded by a physical
process. If the physical process is governed by a parameter-dependent
Hamiltonian $\hamia$ and the initial state of the quantum system
is $\inistate$, the quantum Fisher information of the evolved state
is given by
\begin{equation}
\fishera=4\left[\left\langle \psi_{0}\right|\left(\genatH\right)^{2}\inistate-\left\langle \psi_{0}\right|\genatH\inistate^{2}\right],\label{eq:qme-4}
\end{equation}
where $\genatH\coloneqq\unitat[\dagger]\genat\unitat$, $\genat=i\left(\pd[\a]\unitat\right)\unitat[\dagger]$
is the generator of the infinitesimal translation of $\unitat$ with
respect to the parameter $\a$ and $\unitat=\exp\left(-i\hamia t\right)$.
The optimal initial state that maximizes the quantum Fisher information
is given by
\begin{equation}
\inistate_{\mathrm{opt}}=\frac{\left|\eigenmax\right\rangle +\left|\eigenmin\right\rangle }{\sqrt{2}},\label{eq:6}
\end{equation}
where $\left|\eigenmax\right\rangle $ and $\left|\eigenmin\right\rangle $
are the eigenstates of $\genatH$ corresponding to its largest eigenvalue
$\eigenmax$ and smallest eigenvalue $\eigenmin$, respectively. The
maximum quantum Fisher information is then simplified to
\begin{equation}
\fishera[\alpha,\max]=\left(\eigenmax-\eigenmin\right)^{2}.\label{eq:5}
\end{equation}

Suppose the quantum system has a Hamiltonian $\hamia$. Feedback control
on the system can be introduced to improve the estimation precision.
The optimal control Hamiltonian is the counter-Hamiltonian of the
system Hamiltonian \citep{yuan2015optimal,pang2017optimal},
\begin{equation}
\hamia[\mathrm{c}]=-\hamia[\alpha],\label{eq:7}
\end{equation}
resulting in a total system Hamiltonian
\begin{equation}
\hamia[\alpha,\mathrm{tot}]=\hamia+\hamia[\mathrm{c}].
\end{equation}
Notably, $\hamia[\mathrm{c}]$ is the control Hamiltonian we apply,
which can only use the estimated value of $\alpha$ as the known control
parameter, but the estimated value of $\alpha$ can be iteratively
updated and approach the true value of $\alpha$ asymptotically, leading
to the optimal control Hamiltonian \eqref{eq:7}. By applying an integral
formula for the derivative of an operator exponential,
\begin{equation}
\frac{\partial\mathrm{e}^{M_{\alpha}t}}{\partial\alpha}=\int^{t}_{0}\mathrm{e}^{M_{\alpha}\left(t-\tau\right)}\frac{\partial M_{\alpha}}{\partial\alpha}\mathrm{e}^{M_{\alpha}\tau}d\tau,\label{eq:vov-1-1}
\end{equation}
we obtain
\begin{equation}
\genatH=\int^{t}_{0}\mathrm{e}^{i\hamia[\alpha,\mathrm{tot}]\tau}\left(\pd[\a]\hamia[\alpha]\right)\mathrm{e}^{-i\hamia[\alpha,\mathrm{tot}]\tau}d\tau.\label{eq:vov-1-2}
\end{equation}
With optimal Hamiltonian control, the total Hamiltonian $\hamia[\alpha,\mathrm{tot}]$
becomes a zero operator, which yields
\begin{equation}
\genatH=t\pd[\a]\hamia[\alpha].
\end{equation}
The quantum Fisher information becomes
\begin{equation}
\fishera[\alpha,\max,\mathrm{c}]=\left(\eigenmax[\max,\mathrm{c}]-\eigenmin[\min,\mathrm{c}]\right)^{2}t^{2}\label{eq:8}
\end{equation}
and achieves the Heisenberg scaling, where $\eigenmax[\max,\mathrm{c}]$
and $\eigenmin[\min,\mathrm{c}]$ are the largest and smallest eigenvalue
of $\pd[\a]\hamia[\alpha]$.

\subsection{Dynamical decoupling}

This section presents the basic principles of bang-bang dynamical
decoupling. Consider a quantum system $\mathrm{S}$ coupled with a
bath $\mathrm{B}$. The joint evolution is governed by the joint Hamiltonian
\begin{equation}
\hamiJ=\hamiS+\hamiB+\hamiSB,
\end{equation}
where $\hamia[\mathrm{S}]$ and $\hamia[\mathrm{B}]$ are the system
and bath Hamiltonians, respectively, and $\hamia[\mathrm{SB}]$ is
the system-bath interaction. The interaction Hamiltonian $\hamiSB=\sum_{i}\cs[i]\otimes\cb[i]$
couples the system and the bath, where $\cs[i]$ and $\cb[i]$ are
Hermitian operators on the system and the bath, respectively, leading
to decoherence of the system. The goal of dynamical decoupling is
to transform $\hamiSB$ into $c\idenS\otimes\hamiB^{\prime}$ by unitary
pulses on the system alone, where $c$ is a real number, $I_{\mathrm{S}}$
is the identity operator on the system, and $\hamiB^{\prime}$ is
a Hermitian operator on the bath, thereby effectively eliminating
the coupling between the system and the bath.

The joint evolution of the system and the bath is
\begin{equation}
f\left(t\right)=\exp\left(-i\hamiJ t\right).\label{eq:dd-1}
\end{equation}
To eliminate the interaction between the system and the bath, we define
a set of decoupling unitary operators,
\begin{equation}
\DD=\left\{ U_{1},U_{2},\ldots,U_{m}\right\} ,\label{eq:dd-2}
\end{equation}
which can be applied to the system in a sequence $\left(U_{1},U_{2},\ldots,U_{m}\right)$,
i.e.,
\begin{equation}
\dd[m\tau]=\pulsek[m][\dagger]f\left(\tau\right)\pulsek[m]\pulsek[m-1][\dagger]f\left(\tau\right)\pulsek[m-1]\ldots\pulsek[1][\dagger]f\left(\tau\right)\pulsek[1].\label{eq:dd-3}
\end{equation}
If the pulse interval $\tau$ is sufficiently short, we have
\begin{equation}
\dd[m\tau]\thickapprox\exp\left[-i\left(\frac{1}{m}\sum^{m}_{j=1}\pulsek[j][\dagger]\hamiJ\pulsek[j]\right)m\tau\right],\label{eq:dd-5}
\end{equation}
where $\pulsek[j][\dagger]f\left(\tau\right)\pulsek[j]=\exp\left(-i\pulsek[j][\dagger]\hamiJ\pulsek[j]\tau\right)$
has been used and neglected the terms beyond the first order in $\tau$.
If a decoupling set satisfies that
\begin{equation}
\hamiSBave=\frac{1}{m}\sum^{m}_{j=1}\pulsek[j][\dagger]\hamiSB\pulsek[j]=c\idenS\otimes\hamiB^{'},\label{eq:dd-6}
\end{equation}
the system and the bath are decoupled. This sequence is applied cyclically
from the beginning of the evolution, the system and the bath are decoupled
at the end of each repetition. We refer to one such repetition as
a cycle.

The interaction Hamiltonian between a system of $n$ qubits and a
general bath can be expressed as
\begin{equation}
\hamiSB=\sum_{l_{1},\cdots,l_{n}}\paulil[l_{1}]\otimes\paulil[l_{2}]\otimes\ldots\otimes\paulil[l_{n}]\otimes B_{\boldsymbol{l}},\label{eq:dd-7}
\end{equation}
where $\boldsymbol{l}=\left(l_{1},l_{2},\ldots,l_{n}\right)$, $l_{i}\in\left\{ 0,x,y,z\right\} $
and $\paulil[l_{i}]$ is a Pauli operator ($\paulil[0]=I$). The universal
decoupling set
\begin{equation}
\DD=\left\{ \left.\stackrel[i=1]{n}{\otimes}\paulil[l_{i}]\right|l_{i}\in\left\{ 0,x,y,z\right\} \right\} \label{eq:dd-9}
\end{equation}
gives
\begin{equation}
\hamiSBave=0,\label{eq:dd-10}
\end{equation}
which means it can average out any interaction between the qubit system
and the bath.

A universal decoupling set also exists for general quantum systems
to eliminate system-bath coupling \citep{frydrych2014constructing},
see Appendix~\ref{sec:AppendixA} for more details.

In quantum metrology, dynamical decoupling can also be applied to
remove arbitrary system-bath interaction that could be harmful to
the measurement precision. However, one must also consider how dynamical
decoupling affects the parameter-dependent system Hamiltonian. The
decoupling set averages the system Hamiltonian as
\begin{equation}
\effh[\mathrm{S}]=\frac{1}{m}\sum^{m}_{j=1}\pulsek[j][\dagger]\hamia[\mathrm{S}]\pulsek[j].\label{eq:dd-16}
\end{equation}
Quantum metrology requires that $\effh[\mathrm{S}]$ remain parameter-dependent
so that the parameter can be estimated from the measurement results.

\section{Periodic Hamiltonian driving strategy}

We begin this section with a simple example to reveal an obstacle
in applying dynamical decoupling to quantum metrology, as well as
a solution to it. We then generalize it to the general case and propose
a periodic Hamiltonian driving strategy for quantum metrology with
dynamical decoupling. Finally, we prove the optimality of the periodic
Hamiltonian driving strategy. Our strategy is based on bang-bang dynamical
decoupling and ideal synchronous switching modulation and is applicable
to general quantum metrology under non-Markovian noise.

\subsection{Obstacle to dynamical decoupling in quantum metrology: A simple example}

Consider a two-level system and a bath governed by the joint Hamiltonian
\begin{equation}
\hamiJ=\a\sigma_{z}\otimes\idenB+\idenS\otimes\hamiB+\sigma_{z}\otimes B,\label{eq:phd-1}
\end{equation}
where the system Hamiltonian is $\hamia[\mathrm{S}]=\a\sigma_{z}$,
with $\a$ the parameter to be estimated. Although both decoupling
sets $\left\{ I,\sigma_{x}\right\} $ and $\left\{ I,\sigma_{y}\right\} $
can average out the interaction, they also completely average out
the system Hamiltonian, thereby invalidating the estimation of $\a$.

To encode the parameter $\a$ into the probe in the presence of decoupling
pulses, we switch off the system Hamiltonian during one of the two
intervals between the pulses. For example, if the system Hamiltonian
is induced by an external magnetic field on the qubit with unknown
amplitude to estimate, we turn on and off the magnetic field alternately
between the dynamical decoupling pulses. Suppose the system Hamiltonian
of the second interval is switched off at the $k$-th cycle of dynamical
decoupling. The system Hamiltonian becomes
\begin{equation}
\hamia\left(t\right)=\begin{cases}
\begin{array}{l}
\a\sigma_{z}\\
0_{\mathrm{S}}
\end{array} & \begin{array}{l}
\left(2k-2\right)\tau\leq t<\left(2k-1\right)\tau,\\
\left(2k-1\right)\tau\leq t<2k\tau,
\end{array}\end{cases}\label{eq:phd-2}
\end{equation}
where $0_{\mathrm{S}}$ is zero operator of the system. If we choose
the set $\left\{ I,\sigma_{x}\right\} $ for decoupling, the periodically
driven Hamiltonian $\hamia\left(t\right)$ is averaged as
\begin{equation}
\overline{H}_{\alpha}\left(t\right)=\frac{1}{2}\left(\a I\sigma_{z}I+\sigma_{x}0_{\mathrm{S}}\sigma_{x}\right)=\frac{\a}{2}\sigma_{z},\label{eq:phd-3}
\end{equation}
and the unknown parameter can be encoded into the probe in this case.
For a total evolution time $t=2n\tau$, where $n$ is the number of
dynamical decoupling cycles, Eq.~\eqref{eq:5} yields quantum Fisher
information
\begin{equation}
\fishera=t^{2}\label{eq:phd-4}
\end{equation}
for the parameter $\alpha$, which achieves the Heisenberg scaling.

\subsection{Periodic Hamiltonian driving strategy with dynamical decoupling}

\begin{figure}
\includegraphics[scale=0.38]{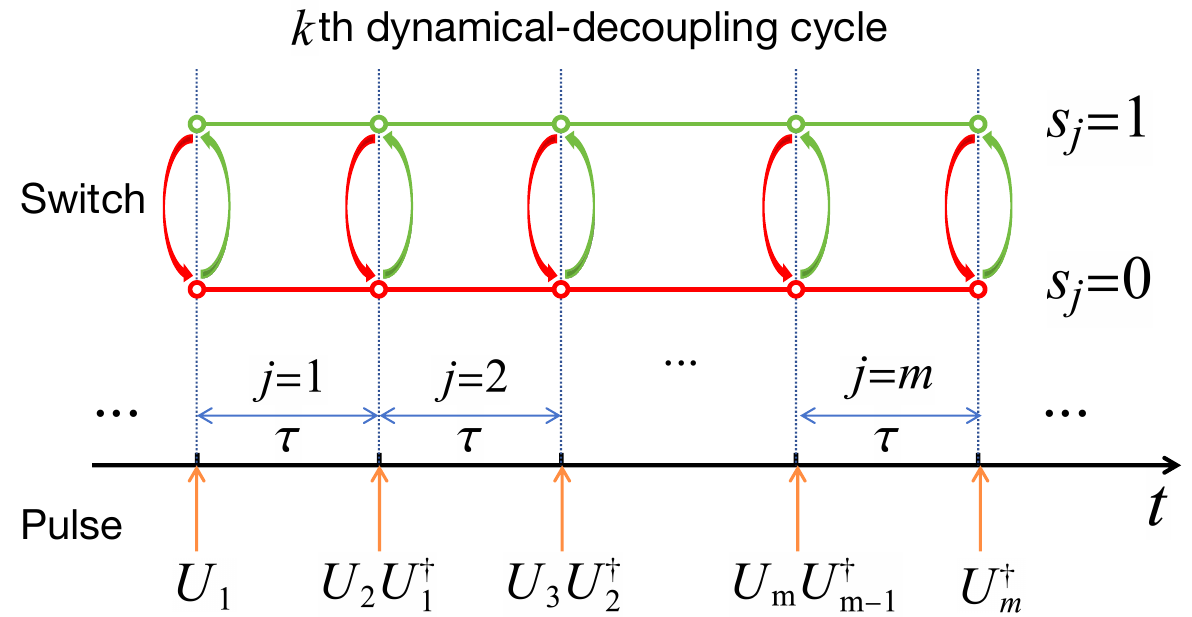}

\caption{\label{fig:strategy}In a dynamical-decoupling cycle, the switch-on
and switch-off operations are indicated by the green and red curved
arrows, respectively, and coincide with the control pulses. Consequently,
the minimum durations of the on and off intervals are both $\tau$.
Green and red segments represent the Hamiltonian being switched on
and off, respectively. All possible driving patterns are shown.}
\end{figure}

We now generalize the above idea. Suppose the original system Hamiltonian
is $\hamia$, and the decoupling operator sequence used to eliminate
the interaction Hamiltonian is $\left(U_{1},U_{2},\ldots,U_{m}\right)$.
The system Hamiltonian is switched on and off across the pulse intervals
at the $k$-th cycle of dynamical decoupling, \foreignlanguage{american}{we
obtain}
\begin{equation}
\hamia\left(\swiseqvec\right)=\begin{cases}
\begin{array}{c}
\swiseq[1]\hamia\\
\swiseq[2]\hamia\\
\vdots\\
\swiseq[m]\hamia
\end{array} & \begin{array}{c}
t_{k}\leq t<t_{k}+\tau,\\
t_{k}+\tau\leq t<t_{k}+2\tau,\\
\vdots\\
t_{k}+\left(m-1\right)\tau\leq t<t_{k+1},
\end{array}\end{cases}\label{eq:phd-5}
\end{equation}
where $t_{k}=m\tau\left(k-1\right)$ is the initial time of the $k$-th
dynamical-decoupling cycle and $\swiseq[1],\swiseq[2],\ldots,\swiseq[m]\in\left\{ 1,0\right\} $
represent the on or off status of the system Hamiltonian. Fig.~\ref{fig:strategy}
depicts a decoupling cycle for the periodic Hamiltonian switching,
where the green and red lines represent the on and off status of the
Hamiltonian and the green and red arrows represent the switch-on and
switch-off operations, respectively. The periodically driven Hamiltonian
is averaged by the dynamical decoupling pulses as
\begin{equation}
\overline{H}_{\alpha}\left(\swiseqvec\right)=\frac{1}{m}\sum^{m}_{j=1}\swiseq[j]\pulsek[j][\dagger]\hamia\pulsek[j].\label{eq:phd-6}
\end{equation}

For the estimation of the parameter $\alpha$, the precision relies
on the way the $\alpha$ is encoded in the effective Hamiltonian $\overline{H}_{\alpha}\left(\swiseqvec\right)$,
which is not necessarily guaranteed to reach the Heisenberg scaling.
However, the Heisenberg scaling can always be achieved by introducing
a control Hamiltonian \citep{yuan2015optimal,pang2017optimal},
\begin{equation}
\overline{H}_{\mathrm{c}}\left(\swiseqvec\right)=-\overline{H}_{\alpha}\left(\swiseqvec\right).\label{eq:phd-7}
\end{equation}
This can be realized by applying a control Hamiltonian $\hamia[\mathrm{c}]=-\hamia$
with the same modulation protocol as the system Hamiltonian to the
system, thereby yielding
\begin{equation}
\hamia[\mathrm{c}]\left(\swiseqvec\right)=-\hamia\left(\swiseqvec\right).\label{eq:phd-7-1}
\end{equation}
Under the action of dynamical-decoupling pulses, optimal effective
control Hamiltonian can be provided for the effective Hamiltonian.

It is worth noting that the control Hamiltonian depends on the true
value of the parameter, which is precisely the quantity to be estimated.
To overcome this obstacle, an adaptive control strategy is required.
In the first round, a rough estimate of the parameter is obtained
without Hamiltonian control, and this estimated value is then used
to construct the control Hamiltonian for the second round of estimation.
In the following rounds, the control Hamiltonian is updated based
on the estimate obtained in the previous round, leading to progressively
improved estimation precision. Consequently, the estimation precision
achieved in the final round can asymptotically approach the theoretical
limit.

From Eq.~\eqref{eq:8}, we obtain the quantum Fisher information
as
\begin{equation}
\fishera\left(\swiseqvec\right)=\left(\eigenmax[\max]\left(\swiseqvec\right)-\eigenmin[\min]\left(\swiseqvec\right)\right)^{2}t^{2},\label{eq:phd-8}
\end{equation}
where $\eigenmax[\max]\left(\swiseqvec\right)$ and $\eigenmin[\min]\left(\swiseqvec\right)$
are the largest and smallest eigenvalues of $\pd[\a]\overline{H}_{\alpha}\left(\swiseqvec\right)$,
and $t=nm\tau$. Our goal is to search over all possible $\swiseqvec$
to identify the optimal switch sequence $\swiseqvec_{\mathrm{opt}}$
that maximizes the quantum Fisher information, i.e.,
\begin{equation}
\fishera[\alpha]\left(\swiseqvec_{\mathrm{opt}}\right)=\underset{\swiseqvec}{\max}\fishera\left(\swiseqvec\right).\label{eq:9}
\end{equation}

For a small number of pulses, Eq.~\eqref{eq:9} can be efficiently
solved by brute-force enumeration. With increasing $m$, however,
the number of possible configurations grows exponentially with the
pulse number, rendering exhaustive search impractical. To address
this challenge, we develop a fast search algorithm for switch sequences.
The algorithm starts from an arbitrary initial switch sequence and
iteratively updates it, where the output of each iteration serves
as the input for the next one, by retaining only those switch flips
that increase the spectral width of $\pd[\a]\overline{H}_{\alpha}\left(\swiseqvec\right)$.
This iterative refinement continues until the quantum Fisher information
reaches an extremum. By repeating the procedure with multiple random
initializations, we reduce the likelihood of convergence to suboptimal
extrema and the maximum quantum Fisher information together with the
corresponding switch sequence is then selected with high probability.
\foreignlanguage{american}{More details are presented in Algorithm}
\ref{alg:Fast-search-algorithm}.
\begin{algorithm}
Input:
\begin{itemize}
\item Operator set, $\left\{ M_{j}\right\} $, $M_{j}=\pd[\a]\pulsek[j][\dagger]\hamia\pulsek[j]/m$.
\item Maximum number of iterations, $L_{\mathrm{\max}}$
\item Number of independent random initializations, $R$
\end{itemize}
Output:
\begin{itemize}
\item Best switch sequence found, $\swiseqvec^{\ast}$
\item Corresponding spectral width, $w^{\ast}$
\end{itemize}
1. Set initialization counter $r=0$.

2. Set iteration counter $l=1$ and initialize $\swiseqvec$ randomly
as $\swiseqvec^{\left(r\right)}$.

3. Compute $\pd[\a]\overline{H}_{\alpha}\left(\swiseqvec^{\left(r\right)}\right)$:

\[
\pd[\a]\overline{H}_{\alpha}\left(\swiseqvec^{\left(r\right)}\right)=\sum^{m}_{j=1}\swiseq[j]^{\left(r\right)}M_{j}.
\]

4. Identify the maximum and minimum eigenvalues $\eigenmax[\max]\left(\swiseqvec^{\left(r\right)}\right)$
and $\eigenmax[\min]\left(\swiseqvec^{\left(r\right)}\right)$ of
$\pd[\a]\overline{H}_{\alpha}\left(\swiseqvec^{\left(r\right)}\right)$,
as well as the corresponding eigenvectors $\left|\psi_{\max}\left(\swiseqvec^{\left(r\right)}\right)\right\rangle $
and $\left|\psi_{\min}\left(\swiseqvec^{\left(r\right)}\right)\right\rangle $.

5. For each $j$, compute
\[
\begin{array}{rl}
\delta_{j}= & \left(-1\right)^{1-\swiseq[j]^{\left(r\right)}}\left[\left\langle \psi_{\max}\left(\swiseqvec^{\left(r\right)}\right)\right|M_{j}\left|\psi_{\max}\left(\swiseqvec^{\left(r\right)}\right)\right\rangle \right.\\
 & \left.-\left\langle \psi_{\min}\left(\swiseqvec^{\left(r\right)}\right)\right|M_{j}\left|\psi_{\min}\left(\swiseqvec^{\left(r\right)}\right)\right\rangle \right].
\end{array}
\]

6. Update all switches simultaneously according to
\[
\swiseq[j]^{\left(r\right)}=\begin{cases}
\begin{array}{c}
1-\swiseq[j]^{\left(r\right)}\\
\swiseq[j]^{\left(r\right)}
\end{array} & \begin{array}{c}
\delta_{j}<0\\
\delta_{j}\geq0.
\end{array}\end{cases}
\]

7. If the switch sequence remains unchanged or $l=L_{\mathrm{\max}}$,
record $\swiseqvec^{\left(r\right)}$, compute $w_{r}=\eigenmax[\max]\left(\swiseqvec^{\left(r\right)}\right)-\eigenmax[\min]\left(\swiseqvec^{\left(r\right)}\right)$
and set $r\leftarrow r+1$; otherwise, set $l\leftarrow l+1$ and
return to step 3.

8. If $r=R$, select the switch sequence that yields the largest spectral
width $w^{\ast}=\underset{r}{\max}\ w_{r}$ among $\left\{ \swiseqvec^{\left(0\right)},\swiseqvec^{\left(1\right)},\ldots,\swiseqvec^{\left(R-1\right)}\right\} $,
denote it by $\swiseqvec^{\ast}$, and output both $\swiseqvec^{\ast}$
and $w^{\ast}$; otherwise, return to step 2.

\caption{\label{alg:Fast-search-algorithm}Fast search algorithm for switch
sequences.}
\end{algorithm}

In each iteration, the dominant computational cost comes from computing
the largest and smallest eigenvalues of $\pd[\a]\overline{H}_{\alpha}\left(\swiseqvec^{\left(r\right)}\right)$
together with the corresponding eigenstates. For a Hilbert-space dimension
$d$, this computation scales polynomially with $d$, while updating
all switch variables scales linearly with $m$. If the algorithm converges
after $L$ iterations and employs $R$ random initializations, the
overall runtime scales approximately as $O\left(RL\right)$ times
the cost of the spectral-width evaluation. In practice, as demonstrated
by the numerical example below, convergence is typically achieved
within only a few iterations.

\subsection{Optimality of the periodic Hamiltonian driving strategy}

In the periodic Hamiltonian driving strategy, the Hamiltonian is switched
only at the pulse instants. Nevertheless, switch operations can in
principle be performed at arbitrary times between two consecutive
pulses. Consequently, optimizing the switch sequence (Eq.~\eqref{eq:9})
under this restriction does not guarantee the maximal quantum Fisher
information.

In the following, we prove that $\fishera[\alpha]\left(\swiseqvec_{\mathrm{opt}}\right)$
remains the maximum even when switching is allowed between two consecutive
pulses. Notably, the proposed periodic Hamiltonian driving strategy
is implemented with the Hamiltonian control given in Eq.~\eqref{eq:phd-7}.

Allowing switching between two consecutive pulses implies that the
duration for which the Hamiltonian is on can range from $0$ to $\tau$,
so $\swiseq[j]$ is no longer a binary value $0$ or $1$ but can
take any in-between value. We denote this new switch status by $\swiseqcons[j]\in\left[0,1\right]$,
which forms a new switch sequence $\swiseqveccons=\left(\swiseqcons[1],\swiseqcons[2],\ldots,\swiseqcons[m]\right)$.

Consider a periodically driven Hamiltonian with a switch sequence
$\swiseqveccons=\left(\swiseqcons[1],\swiseqcons[2],\ldots,\swiseqcons[m]\right)$.
By setting $\swiseqcons[i]$ to $0$ or $1$, we obtain two modified
switch sequences,
\begin{equation}
\swiseqveccons_{\swiseqcons[i]\rightarrow0}=\left(\swiseqcons[1],\ldots,\swiseqcons[i-1],0,\swiseqcons[i+1],\ldots,\swiseqcons[m]\right)\label{eq:too-1}
\end{equation}
and
\begin{equation}
\swiseqveccons_{\swiseqcons[i]\rightarrow1}=\left(\swiseqcons[1],\ldots,\swiseqcons[i-1],1,\swiseqcons[i+1],\ldots,\swiseqcons[m]\right).\label{eq:too-2}
\end{equation}
If we can prove that
\begin{equation}
\fishera\left(\swiseqveccons\right)\leq\max\left\{ \fishera\left(\swiseqveccons_{\swiseqcons[i]\rightarrow0}\right),\fishera\left(\swiseqveccons_{\swiseqcons[i]\rightarrow1}\right)\right\} ,\label{eq:too-3}
\end{equation}
it follows that the periodic Hamiltonian driving strategy is optimal
by iterating the same proof strategy on the rest of the switch operations.

We first consider a function
\begin{equation}
G\left(x\right)=g_{1}+xg_{2},\label{eq:too-4}
\end{equation}
where
\begin{equation}
\begin{array}{rl}
g_{1}= & \pd[\a]\left(\hamia[\alpha]\left(\swiseqveccons\right)-\frac{1}{m}\swiseqcons[i]\pulsek[i][\dagger]\hamia\pulsek[i]\right),\\
g_{2}= & \pd[\a]\left(\frac{1}{m}\pulsek[i][\dagger]\hamia\pulsek[i]\right),
\end{array}\label{eq:too-5}
\end{equation}
are Hermitian operators and $0\leq x\leq1$. Let $\lambda_{\max}\left(x\right)$
and $\lambda_{\min}\left(x\right)$ be the maximum and minimum eigenvalues
of $G\left(x\right)$, respectively, we have
\begin{equation}
\begin{array}{rl}
\lambda_{\max}\left(x\right)= & \underset{\left|\varphi\right\rangle }{\max}\left\langle \varphi\right|G\left(x\right)\left|\varphi\right\rangle ,\\
\lambda_{\min}\left(x\right)= & \underset{\left|\varphi\right\rangle }{\min}\left\langle \varphi\right|G\left(x\right)\left|\varphi\right\rangle ,
\end{array}\label{eq:too-6}
\end{equation}
where $\left|\varphi\right\rangle $ is an arbitrary pure state. For
any $\left|\varphi\right\rangle $,
\begin{equation}
\lambda_{\left|\varphi\right\rangle }\left(x\right)=\left\langle \varphi\right|G\left(x\right)\left|\varphi\right\rangle \label{eq:too-7}
\end{equation}
is a affine function, so $\lambda_{\max}\left(x\right)$ and $\lambda_{\min}\left(x\right)$
are convex and concave functions (See Appendix~\ref{sec:AppendixB}
for the proof), respectively. Let
\begin{equation}
\delta\lambda^{2}\left(x\right)=\left(\lambda_{\max}\left(x\right)-\lambda_{\min}\left(x\right)\right)^{2}.\label{eq:too-8}
\end{equation}
It is shown in Appendix~\ref{sec:AppendixC} that this is a convex
function. Since
\begin{equation}
\begin{array}{rl}
\fishera\left(\swiseqveccons\right)= & \delta\lambda^{2}\left(\swiseqcons[i]\right)t^{2},\\
\fishera\left(\swiseqveccons_{\swiseqcons[i]\rightarrow0}\right)= & \delta\lambda^{2}\left(0\right)t^{2},\\
\fishera\left(\swiseqveccons_{\swiseqcons[i]\rightarrow1}\right)= & \delta\lambda^{2}\left(1\right)t^{2},
\end{array}\label{eq:too-9}
\end{equation}
we obtain Eq.~\eqref{eq:too-3}.

This result implies that, within each pulse interval, the Hamiltonian
should be either fully switched on or completely switched off, and
the optimal modulation strategy must lie among such binary configurations.
The key observation is that each pulse interval contributes a Hamiltonian
term to the effective parameter generator $\pd[\a]\overline{H}_{\alpha}\left(\swiseqvec\right)$.
These contributions may either enhance or reduce the overall spectral
width of the generator, which directly determines the quantum Fisher
information under the optimal Hamiltonian control. If the contribution
from a given interval is constructive, partially turning on the Hamiltonian
would only reduce its beneficial effect, so the optimal choice is
to keep it fully on. Conversely, if the contribution is detrimental,
any nonzero fraction would decrease the achievable precision, making
it optimal to switch the Hamiltonian completely off. Therefore, intermediate
driving amplitudes cannot outperform these two extreme choices, and
the optimal modulation necessarily takes a binary form.

\section{Examples}

In this section, we present several examples to demonstrate the effectiveness
of the proposed strategy. The first and second examples consider the
estimation of the magnitude and direction of a magnetic field, respectively,
while the third example focuses on the estimation of the interaction
Hamiltonian direction.

\subsection{Estimation of magnetic field strength\label{subsec:IVA}}

We consider a spin-$\frac{1}{2}$ particle in an external magnetic
field. The Hamiltonian of the particle is
\begin{equation}
\hamiS=A\sigma_{z},\label{eq:IVA1}
\end{equation}
where $A$ is the amplitude of the magnetic field to be estimated.
The general interaction Hamiltonian between the particle and the bath
is
\begin{equation}
\hamiSB=\sum_{j=x,y,z}\sigma_{j}\otimes B_{j},\label{eq:IVA1-1}
\end{equation}
where $B_{j}$ is non-zero for $j=x,y,z$. The decoupling operator
set for this noise is $\DD=\left\{ I,\sigma_{x},\sigma_{y},\sigma_{z}\right\} $.

This decoupling operator set will average out the parameter-dependent
system Hamiltonian, making it impossible to estimate the parameter.
However, the periodic Hamiltonian driving strategy effectively resolves
this problem. According to Eq.~\eqref{eq:phd-8}, we can obtain the
quantum Fisher information corresponding to all possible switch sequences,
as shown in Table~\ref{tab:case1}, the quantum Fisher information
is maximized when the switch sequence is
\begin{equation}
\swiseqvec_{\mathrm{opt}}=\left(1,0,0,1\right)\ {\rm or}\;\left(0,1,1,0\right),
\end{equation}
 with
\begin{equation}
\fishera[A]\left(\swiseqvec_{\mathrm{opt}}\right)=t^{2}.
\end{equation}

\begin{figure}
\subfloat[\label{fig:example1_a}]{\includegraphics[scale=0.3]{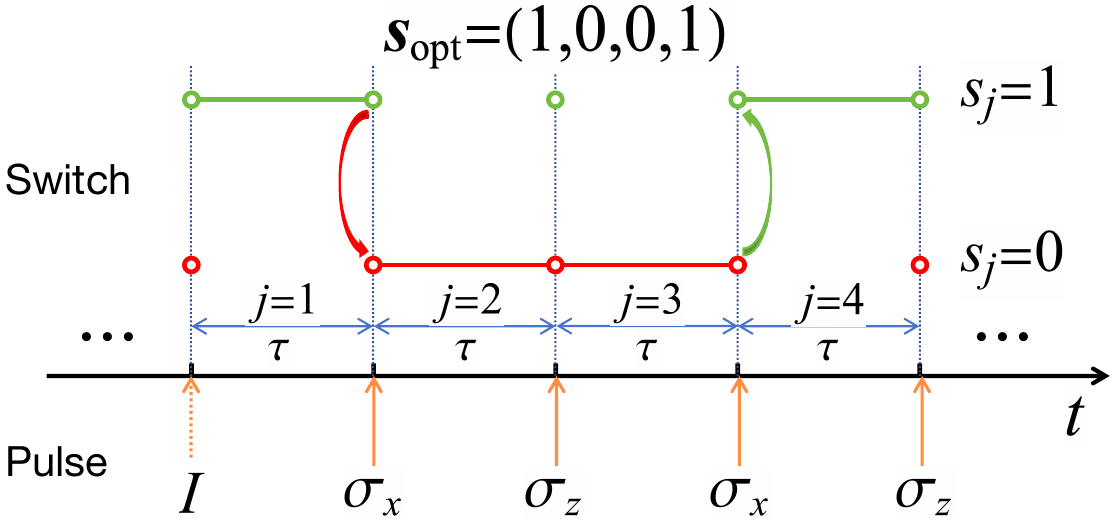}

}

\subfloat[\label{fig:example1_b}]{\includegraphics[scale=0.28]{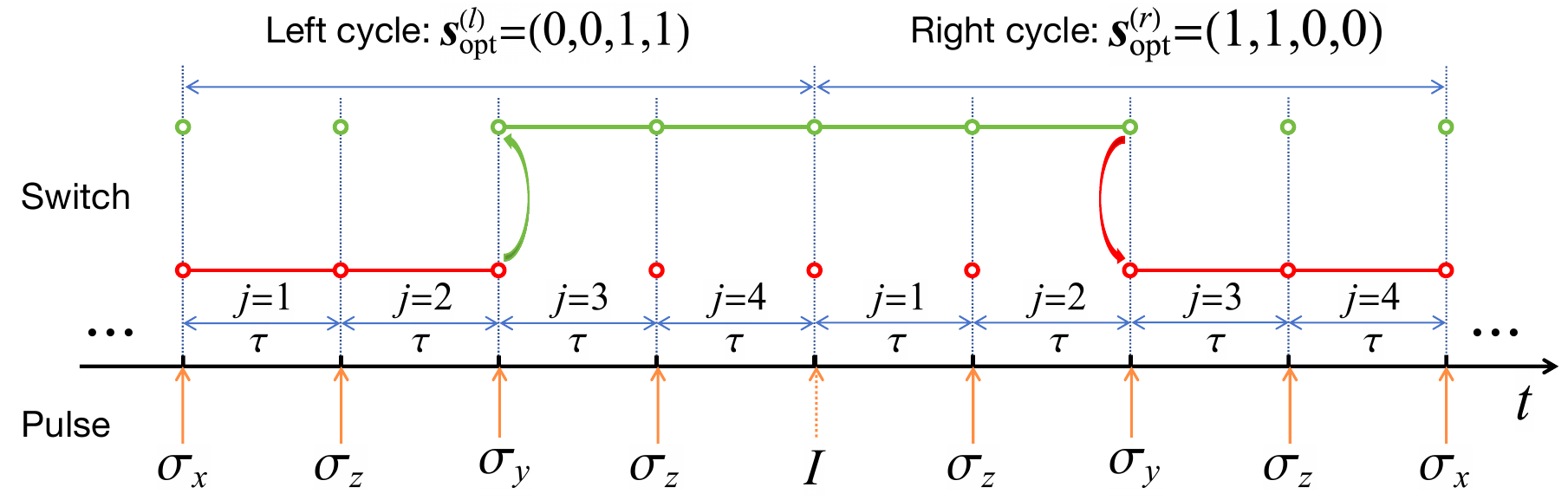}

}

\caption{\label{fig:example1}The switch sequence $\protect\swiseqvec_{\mathrm{opt}}=\left(1,0,0,1\right)$
indicates that the Hamiltonian is switched off before entering the
second pulse interval and switched on before entering the fourth,
as shown in (a). When a single decoupling cycle is used as the basic
unit, each cycle requires, on average, one switch-on operation, one
switch-off operation, and four pulses. By rearranging the switch sequences
and operator ordering of two consecutive cycles, the equivalent implementation
shown in (b) reduces the average cost to one switch operation and
three pulses per cycle while preserving the same estimation precision.}
\end{figure}

The two switch sequences apply the system Hamiltonian during different
pulse intervals: in one sequence, the corresponding decoupling operators
commute with the Hamiltonian, whereas in the other, they anti-commute
with it. Both schemes maximize the accumulated quantum Fisher information
of the unknown parameter. Taking $\swiseqvec_{\mathrm{opt}}=\left(1,0,0,1\right)$
as an example, a decoupling cycle for the periodic Hamiltonian switching
is shown in Fig.~\ref{fig:example1_a}, which requires one switch-on
operation, one switch-off operation, and four pulses $\sigma_{x}$,
$\sigma_{z}$, $\sigma_{x}$, and $\sigma_{z}$.
\begin{table}
\begin{tabular}{|c|c|c|c|}
\hline 
$\swiseqvec$ & $\fishera[A]\left(\swiseqvec\right)/t^{2}$ & $\swiseqvec$ & $\fishera[A]\left(\swiseqvec\right)/t^{2}$\tabularnewline
\hline 
\hline 
$\left(0,0,0,0\right)$ & $0$ & $\left(1,0,0,0\right)$ & $1/4$\tabularnewline
\hline 
$\left(0,0,0,1\right)$ & $1/4$ & $\left(1,0,0,1\right)$ & $1$\tabularnewline
\hline 
$\left(0,0,1,0\right)$ & $1/4$ & $\left(1,0,1,0\right)$ & $0$\tabularnewline
\hline 
$\left(0,0,1,1\right)$ & $0$ & $\left(1,0,1,1\right)$ & $1/4$\tabularnewline
\hline 
$\left(0,1,0,0\right)$ & $1/4$ & $\left(1,1,0,0\right)$ & $0$\tabularnewline
\hline 
$\left(0,1,0,1\right)$ & $0$ & $\left(1,1,0,1\right)$ & $1/4$\tabularnewline
\hline 
$\left(0,1,1,0\right)$ & $1$ & $\left(1,1,1,0\right)$ & $1/4$\tabularnewline
\hline 
$\left(0,1,1,1\right)$ & $1/4$ & $\left(1,1,1,1\right)$ & $0$\tabularnewline
\hline 
\end{tabular}

\caption{\label{tab:case1}All possible switch sequences are listed with their
corresponding quantum Fisher information scaled by $t^{2}$. The maximum
quantum Fisher information $t^{2}$ is attained by $\protect\swiseqvec=\left(0,1,1,0\right)$
and $\protect\swiseqvec=\left(1,0,0,1\right)$.}
\end{table}

To further reduce the switch frequency and decrease the number of
pulses, we rearrange the switch sequence and the order of decoupling
operators. As shown in Fig.~\ref{fig:example1_b}, we consider two
consecutive decoupling cycles: for the left cycle, the switch sequence
is changed from $\swiseqvec_{\mathrm{opt}}=\left(1,0,0,1\right)$
to $\swiseqvec^{\left(l\right)}_{\mathrm{opt}}=\left(0,0,1,1\right)$,
and the operator order in the decoupling set is changed from $\left(I,\sigma_{x},\sigma_{y},\sigma_{z}\right)$
to $\left(\sigma_{x},\sigma_{y},I,\sigma_{z}\right)$ accordingly;
for the right cycle, both the switch sequence and the operator order
are the reverse of those of the left cycle, i.e., $\swiseqvec^{\left(r\right)}_{\mathrm{opt}}=\left(1,1,0,0\right)$
and $\left(\sigma_{z},I,\sigma_{y},\sigma_{x}\right)$. By iterating
these two combined decoupling cycles, we obtain a periodic Hamiltonian
driving strategy in which each decoupling cycle requires only one
switch-on or switch-off operation and three pulses $\sigma_{z}$,
$\sigma_{y}$, and $\sigma_{z}$ to achieve the same estimation precision.

\subsection{Estimation of magnetic field direction\label{subsec:IVA-1}}

We consider a spin-$\frac{1}{2}$ particle in an external magnetic
field again. The Hamiltonian of the particle is
\begin{equation}
\hamia[\mathrm{S}]=A\left(\cos\left(\theta\right)\sigma_{x}+\sin\left(\theta\right)\sigma_{z}\right),\label{eq:IVA1-2}
\end{equation}
where $\theta\in\left[0,2\pi\right)$ is the angle between the direction
of the magnetic field and the $x$ axis. Suppose the interaction Hamiltonian
between the particle and the bath is
\begin{equation}
\hamiSB=\sigma_{x}\otimes B,\label{eq:IVA1-1-1}
\end{equation}
which is bit-flip noise on the particle. The decoupling operator set
for this noise is $\DD_{1}=\left\{ I,\sigma_{y}\right\} $ or $\DD_{2}=\left\{ I,\sigma_{z}\right\} $.

Suppose the switch sequences based on these two decoupling sequences
are $\swiseqvec_{1}$ and $\swiseqvec_{2}$, respectively. We show
all possible switch sequences and the corresponding quantum Fisher
information in Table~\ref{tab:case2}. With the periodic Hamiltonian
driving strategy, we obtain the quantum Fisher information as
\begin{equation}
\fishera[\theta]\left(\swiseqvec_{\mathrm{opt}}\right)=\begin{cases}
\begin{array}{c}
A^{2}t^{2}\\
4A^{2}t^{2}\cos^{2}\left(\theta\right)
\end{array} & \begin{array}{c}
\theta\in\left[\frac{\pi}{3},\frac{2\pi}{3}\right]\cup\left[\frac{4\pi}{3},\frac{5\pi}{3}\right]\\
\mathrm{otherwise}.
\end{array}\end{cases}
\end{equation}
When $\theta\in\left[\pi/3,2\pi/3\right]$ or $\theta\in\left[4\pi/3,5\pi/3\right]$,
we can choose either of the two decoupling sets, and the Hamiltonian
is turned on and off alternately between consecutive intervals between
the pulses. Otherwise, decoupling set $\DD_{2}$ is used, and the
system Hamiltonian is applied throughout.
\begin{table}
\begin{tabular}{|c|c|c|c|}
\hline 
$\swiseqvec_{1}$ & $\fishera[\theta]\left(\swiseqvec_{1}\right)/t^{2}$ & $\swiseqvec_{2}$ & $\fishera[\theta]\left(\swiseqvec_{2}\right)/t^{2}$\tabularnewline
\hline 
\hline 
$\left(0,0\right)$ & $0$ & $\left(0,0\right)$ & $0$\tabularnewline
\hline 
$\left(0,1\right)$ & $A^{2}$ & $\left(0,1\right)$ & $A^{2}$\tabularnewline
\hline 
$\left(1,0\right)$ & $A^{2}$ & $\left(1,0\right)$ & $A^{2}$\tabularnewline
\hline 
$\left(1,1\right)$ & $0$ & $\left(1,1\right)$ & $4A^{2}\cos^{2}\left(\theta\right)$\tabularnewline
\hline 
\end{tabular}

\caption{\label{tab:case2}All possible switch sequences of $\protect\swiseqvec_{1}$
and $\protect\swiseqvec_{2}$ for different decoupling sets $\protect\DD_{1}$
and $\protect\DD_{2}$ are listed with their corresponding quantum
Fisher information scaled by $t^{2}$. For different values of $\theta$,
different strategies are required to obtain the maximum quantum Fisher
information. When $\theta\in\left[\pi/3,2\pi/3\right]\cup\left[4\pi/3,5\pi/3\right]$,
$\protect\swiseqvec_{1}=\left(0,1\right)$, $\protect\swiseqvec_{1}=\left(1,0\right)$,
$\protect\swiseqvec_{2}=\left(0,1\right)$, and $\protect\swiseqvec_{2}=\left(1,0\right)$
can all achieve the maximum quantum Fisher information $A^{2}t^{2}$;
otherwise, $\protect\swiseqvec_{2}=\left(1,1\right)$ achieves the
maximum quantum Fisher information $4A^{2}\cos^{2}\left(\theta\right)t^{2}$.}
\end{table}

\begin{figure}
\subfloat[\label{fig:example2_a}]{\includegraphics[scale=0.4]{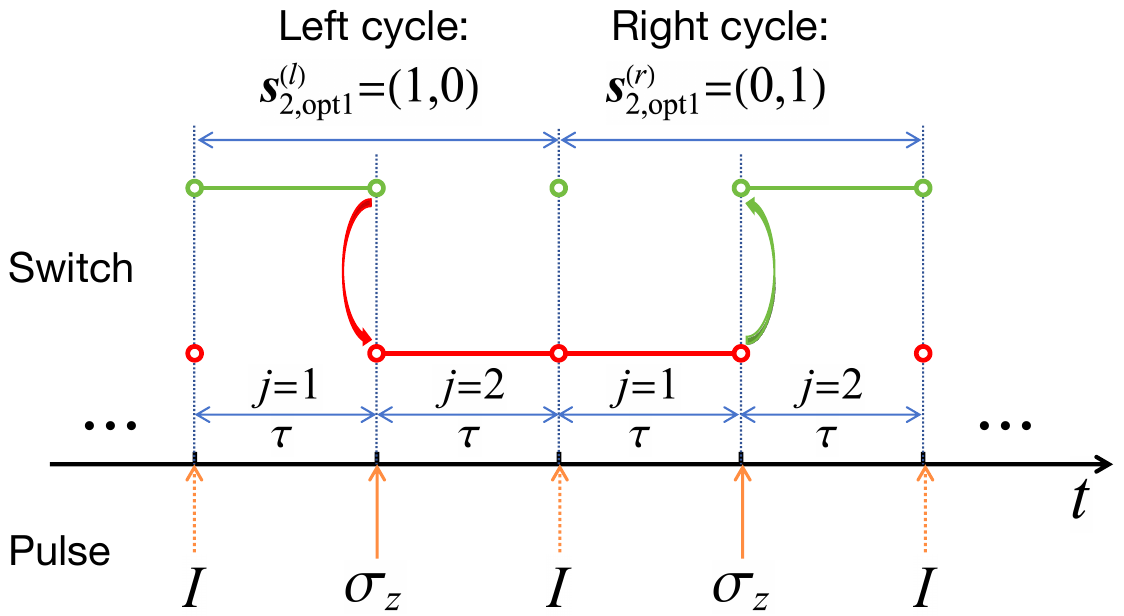}

}

\subfloat[\label{fig:example2_b}]{\includegraphics[scale=0.4]{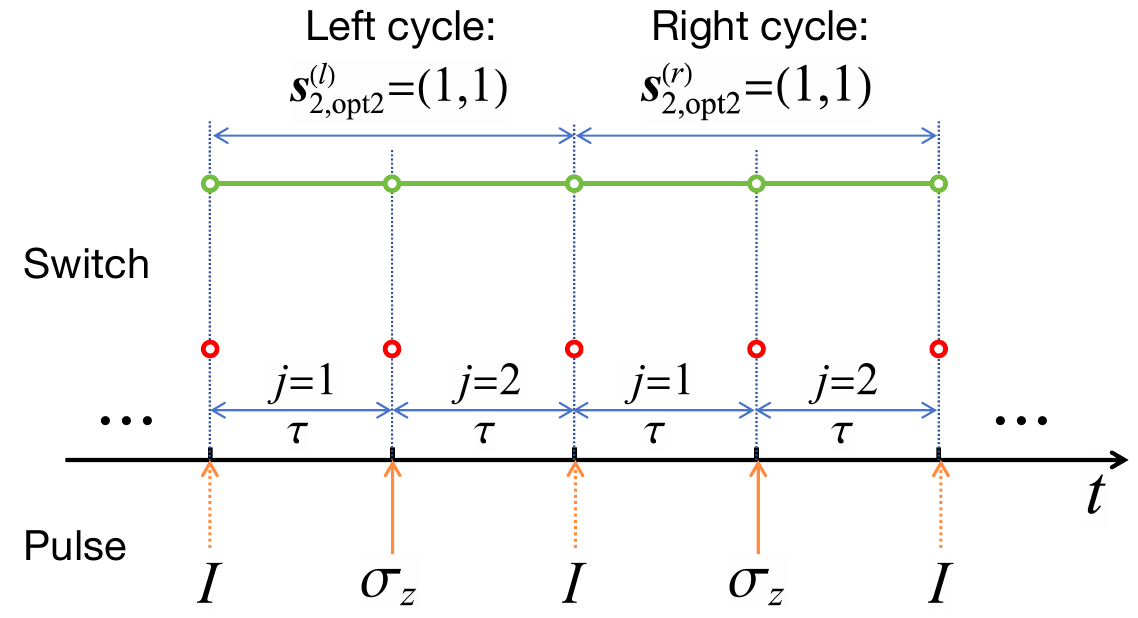}

}

\caption{\label{fig:example2}We employ the pulse set $\protect\DD_{2}=\left\{ I,\sigma_{z}\right\} $
to eliminate noise. When $\theta\in\left[\pi/3,2\pi/3\right]\cup\left[4\pi/3,5\pi/3\right]$,
the optimal switch sequence is $\protect\swiseqvec_{2,\mathrm{opt}1}=\left(1,0\right)$.
By reordering the switch sequences and operator ordering of two consecutive
decoupling cycles, the equivalent implementation shown in (a) achieves
the highest estimation precision with only one pulse and one switch
operation (either on or off) per cycle. Otherwise, the optimal switch
sequence becomes $\protect\swiseqvec_{2,\mathrm{opt}2}=\left(1,1\right)$.
As shown in (b), a simple reordering of the operators yields an equivalent
implementation requiring only one pulse and no switch operation per
cycle while maintaining the same estimation precision.}
\end{figure}

To further reduce the switch frequency and the number of pulses, we
optimize two adjacent decoupling cycles following the same way as
in the first example. Take the decoupling set $\DD_{2}=\left\{ I,\sigma_{z}\right\} $
as an example. When $\theta\in\left[\pi/3,2\pi/3\right]\cup\left[4\pi/3,5\pi/3\right]$,
the switch sequences of the left and right decoupling cycles are set
to $\swiseqvec^{\left(l\right)}_{2,\mathrm{opt1}}=\left(1,0\right)$
and $\swiseqvec^{\left(r\right)}_{2,\mathrm{opt1}}=\left(0,1\right)$,
and the corresponding operator orders are set to $\left(I,\sigma_{z}\right)$
and $\left(\sigma_{z},I\right)$. In this case, each decoupling cycle
requires one switch-on or switch-off operation and one pulse, as illustrated
in Fig.~\ref{fig:example2_a}. For other $\theta$, the operator
orders of the two decoupling cycles are also set to $\left(I,\sigma_{z}\right)$
and $\left(\sigma_{z},I\right)$. In this case, no switch operation
is needed and each decoupling cycle requires only one pulse.

\subsection{Estimation of coupling direction\label{subsec:IVA-2}}

We consider a three-qubit system with the Hamiltonian
\begin{equation}
\hamiS=\sin\varphi\left(\sigma_{x}\otimes\sigma_{x}\otimes I\right)+\cos\varphi\left(I\otimes\sigma_{z}\otimes\sigma_{z}\right),
\end{equation}
where $\varphi$ parametrizes a direction in the interaction-operator
space, determining the relative weight of $X$-type and $Z$-type
two-body couplings. The coupling between the qubit system and the
bath is general, i.e., 
\begin{equation}
\hamiSB=\sum_{l_{1},l_{2},l_{3}}\paulil[l_{1}]\otimes\paulil[l_{2}]\otimes\paulil[l_{3}]\otimes B_{\boldsymbol{l}},
\end{equation}
which implies that the set of decoupling operators is $D=\left\{ \left.\stackrel[i=1]{3}{\otimes}\paulil[l_{i}]\right|l_{i}\in\left\{ 0,x,y,z\right\} \right\} $
and contains $64$ elements. A brute-force search for $\swiseqvecopt$
requires $2^{64}\thickapprox1.8\times10^{19}$ enumerations, which
is a task that is difficult to accomplish. In contrast, our algorithm
can solve this problem efficiently.

Suppose that the decoupling operators are applied in the following
order: $\paulil[0]\otimes\paulil[0]\otimes\paulil[0]$, $\paulil[0]\otimes\paulil[0]\otimes\paulil[x]$,
$\ldots$, $\paulil[z]\otimes\paulil[z]\otimes\paulil[z]$. We take
$L_{\max}=100$, $R=1000$, and the operator set $\left\{ \left.\pulsek[j][\dagger]\pd[\varphi]\hamiS\pulsek[j]/64\right|\pulsek[j]\in D\right\} $
as inputs of the algorithm. Assuming $\varphi=\pi/3$, applying algorithm
\ref{alg:Fast-search-algorithm} yields the best spectral width as
$w^{\ast}=\sqrt{3}/2$ and the corresponding switch sequence as
\begin{equation}
\begin{array}{rl}
\swiseqvec^{\ast}= & \left(1,0,0,1,0,1,1,0,0,1,1,0,1,0,0,1,\right.\\
 & 1,0,0,1,0,1,1,0,0,1,1,0,1,0,0,1,\\
 & 1,0,0,1,0,1,1,0,0,1,1,0,1,0,0,1,\\
 & \left.1,0,0,1,0,1,1,0,0,1,1,0,1,0,0,1\right).
\end{array}
\end{equation}
To demonstrate the efficiency of the algorithm, we record and analyze
additional details of its execution. From $1000$ initializations,
the fractions yielding spectral widths $\sqrt{3}/2$, $1/2$ and $0$
are $0.839$, $0.145$ and $0.016$, respectively. Among those initializations
converging to $\sqrt{3}/2$ width, the fractions requiring $2$ and
$3$ iterations to reach this width are $0.89$ and $0.11$, respectively.
Furthermore, within this subset, the fractions attaining the best
found spectral width $\sqrt{3}/2$ with the switch sequences $\swiseqvec^{\ast}$
and its bitwise negation $\boldsymbol{1}-\swiseqvec^{\ast}$ are $0.492$
and $0.508$, respectively, where $\boldsymbol{1}$ denotes the $1\times64$
all-ones vector. The data show that each initialization converges
rapidly and, with high probability, reaches the best spectral width
$w^{\ast}$, thereby requiring only limited computational complexity
to obtain the maximal quantum Fisher information,
\begin{equation}
\fishera[\varphi]\left(\swiseqvec^{\ast}\right)=\fishera[\varphi]\left(\boldsymbol{1}-\swiseqvec^{\ast}\right)=\frac{3}{4}t^{2}.
\end{equation}
In fact, it can be proven that the best spectral width $\sqrt{3}/2$
found by the search algorithm is indeed the global maximum spectral
width. A proof is provided in Appendix~\ref{sec:AppendixD}.

\section{Discussion and conclusion}

The present work focuses on single-parameter estimation, but the underlying
idea of periodic Hamiltonian driving is not restricted to this scenario.
In multi-parameter quantum metrology, the scalar quantum Fisher information
is replaced by the quantum Fisher information matrix, and the estimation
performance is characterized by suitable matrix-based figures of merit.
The proposed driving strategy can still be employed to preserve parameter
encoding while maintaining the noise-suppression capability of dynamical
decoupling. However, unlike the single-parameter case, where the optimization
objective is directly related to the spectral width of an effective
generator, multi-parameter estimation generally involves parameter
trade-offs and measurement incompatibility. Consequently, whether
the binary-switching optimality established here extends to general
matrix-based objectives remains an open question. Investigating the
application of periodic Hamiltonian driving to multi-parameter quantum
metrology is therefore an interesting open problem.

In realistic experimental systems, the environmental noise often contains
both non-Markovian and Markovian contributions. Since dynamical decoupling
primarily suppresses noise components with finite temporal correlations,
the effectiveness of the present protocol depends on the relative
strength of these two contributions. When the non-Markovian component
dominates, periodic Hamiltonian driving can preserve parameter encoding
while retaining the noise-suppression advantage of dynamical decoupling.
As the Markovian component becomes increasingly important, the achievable
precision is progressively limited by the residual decoherence that
cannot be removed by dynamical decoupling. Therefore, the advantage
of the protocol is expected to decrease smoothly rather than disappear
abruptly as the noise becomes more Markovian.

The periodic Hamiltonian driving strategy introduces a novel method
for quantum metrology in the presence of non-Markovian noise, addressing
the incompatibility between noise suppression and parameter encoding
in dynamical decoupling. We further demonstrate that the proposed
strategy achieves the highest estimation precision attainable within
the framework of periodic Hamiltonian driving. Finally, three examples
are provided to show the performance of the strategy and further optimization
that reduces implementation complexity. Our approach is effective
for quantum metrology with non-Markovian noise and has potential applications
in quantum simulation and quantum computation.
\begin{acknowledgments}
This work is supported by National Natural Science Foundation of China
(Grant No. 12075323), the Natural Science Foundation of Guangdong
Province of China (Grant No. 2025A1515011440) and the Innovation Program
for Quantum Science and Technology (Grant No. 2021ZD0300702).
\end{acknowledgments}

\bibliographystyle{apsrev4-2}
\bibliography{reference}

\appendix
\onecolumngrid

\section{Universal decoupling set for general quantum systems\label{sec:AppendixA}}

Suppose the dimension of a quantum system is $d$. One can define
shift operators and phase operators as
\begin{equation}
X_{d}=\sum^{d-1}_{k=0}\left|\left(k+1\right)\ \mathrm{mod}\ d\right\rangle \left\langle k\right|\label{eq:dd-11}
\end{equation}
and
\begin{equation}
Z_{d}=\sum^{d-1}_{k=0}\omega^{k}_{d}\left|k\right\rangle \left\langle k\right|,\label{eq:dd-12}
\end{equation}
respectively, where $\omega_{d}=\mathrm{e}^{2\pi i/d}$. These two
operators generate a decoupling set
\begin{equation}
\DD=\left\{ \left.X^{i}_{d}Z^{j}_{d}\right|i,j\in\left\{ 0,1,2,\ldots,d-1\right\} \right\} ,\label{eq:dd-13}
\end{equation}
which satisfies unitarity $\left(X^{i}_{d}Z^{j}_{d}\right)^{\dagger}X^{i}_{d}Z^{j}_{d}=I$,
orthogonality $\mathrm{Tr}\left[\left(X^{i}_{d}Z^{j}_{d}\right)^{\dagger}X^{m}_{d}Z^{n}_{d}\right]=d\delta_{im}\delta_{jn}$,
and tracelessness $\mathrm{Tr}\left(X^{i}_{d}Z^{j}_{d}\right)=0$
unless $i=j=0$.

For any $d\times d$ operator $A_{d}$, we have

\begin{equation}
\sum^{d-1}_{i,j=0}\left(X^{i}_{d}Z^{j}_{d}\right)^{\dagger}A_{d}X^{i}_{d}Z^{j}_{d}=\sum^{d-1}_{m,n=0}\left(\sum^{d-1}_{j=0}\omega^{j\left(n-m\right)}_{d}\right)\left(\sum^{d-1}_{i=0}\left\langle \left(m+i\right)\ \mathrm{mod}\ d\right|A_{d}\left|\left(n+i\right)\ \mathrm{mod}\ d\right\rangle \right)\left|m\right\rangle \left\langle n\right|.
\end{equation}

\noindent For $m=n$, $\sum^{d-1}_{j=0}\omega^{j\left(n-m\right)}_{d}$
equals $d$; otherwise $\sum^{d-1}_{j=0}\omega^{j\left(n-m\right)}_{d}$
vanishes. Since
\begin{equation}
\sum^{d-1}_{i=0}\left\langle \left(m+i\right)\ \mathrm{mod}\ d\right|A_{d}\left|\left(m+i\right)\ \mathrm{mod}\ d\right\rangle =\mathrm{Tr}A_{d},
\end{equation}
we obtain
\begin{equation}
\sum^{d-1}_{i,j=0}\left(X^{i}_{d}Z^{j}_{d}\right)^{\dagger}A_{d}X^{i}_{d}Z^{j}_{d}=d\mathrm{Tr}A_{d}I_{d},
\end{equation}
where $I_{d}$ is the $d$-dimensional identity operator.

When this decoupling set acts on any component $S_{i}\otimes B_{i}$
of $\hamiSB$, it yields
\begin{equation}
\sum^{d-1}_{i,j=0}\left(X^{i}_{d}Z^{j}_{d}\right)^{\dagger}\left(S_{i}\otimes B_{i}\right)X^{i}_{d}Z^{j}_{d}=d\mathrm{Tr}\left(S_{i}\right)\idenS\otimes B_{i}.\label{eq:dd-14}
\end{equation}
Since $\hamiSB$ can always be decomposed in terms of the traceless
operators, we obtain
\begin{equation}
\hamiSBave=0,\label{eq:dd-15}
\end{equation}
thereby eliminating arbitrary system-bath interaction.

\section{Convexity and Concavity of $\lambda_{\max}\left(x\right)$ and $\lambda_{\min}\left(x\right)$\label{sec:AppendixB}}

First, we show that $\lambda_{\max}\left(x\right)$ is a convex function.
The function $\lambda_{\max}\left(x\right)$ is convex if and only
if, for any $x_{1}$, $x_{2}$, and $c\in\left[0,1\right]$,
\begin{equation}
\lambda_{\max}\left(cx_{1}+\left(1-c\right)x_{2}\right)\leq c\lambda_{\max}\left(x_{1}\right)+\left(1-c\right)\lambda_{\max}\left(x_{2}\right).\label{eq:B1}
\end{equation}
The function $\lambda_{\left|\varphi\right\rangle }\left(x\right)$
is a affine function of $x$, which implies
\begin{equation}
\lambda_{\left|\varphi\right\rangle }\left(cx_{1}+\left(1-c\right)x_{2}\right)=c\lambda_{\left|\varphi\right\rangle }\left(x_{1}\right)+\left(1-c\right)\lambda_{\left|\varphi\right\rangle }\left(x_{2}\right).\label{eq:B2}
\end{equation}
From Eq.~\eqref{eq:too-6} and Eq.~\eqref{eq:B2}, we obtain
\begin{equation}
\begin{array}{rl}
\lambda_{\max}\left(cx_{1}+\left(1-c\right)x_{2}\right)= & \underset{\left|\varphi\right\rangle }{\max}\lambda_{\left|\varphi\right\rangle }\left(cx_{1}+\left(1-c\right)x_{2}\right)\\
= & \underset{\left|\varphi\right\rangle }{\max}\left(c\lambda_{\left|\varphi\right\rangle }\left(x_{1}\right)+\left(1-c\right)\lambda_{\left|\varphi\right\rangle }\left(x_{2}\right)\right)\\
\leq & c\underset{\left|\varphi\right\rangle }{\max}\lambda_{\left|\varphi\right\rangle }\left(x_{1}\right)+\left(1-c\right)\underset{\left|\varphi\right\rangle }{\max}\lambda_{\left|\varphi\right\rangle }\left(x_{2}\right)\\
= & c\lambda_{\max}\left(x_{1}\right)+\left(1-c\right)\lambda_{\max}\left(x_{2}\right),
\end{array}
\end{equation}
which proves Eq.~\eqref{eq:B1}.

Similarly, one can prove that $\lambda_{\min}\left(x\right)$ is a
concave function of $x$.

\section{Convexity of $\delta\lambda^{2}\left(x\right)$\label{sec:AppendixC}}

We define the difference between $\lambda_{\max}\left(x\right)$ and
$\lambda_{\min}\left(x\right)$ as $\delta\lambda\left(x\right)\coloneqq\lambda_{\max}\left(x\right)-\lambda_{\min}\left(x\right)$,
and it is nonnegative. A function is convex if and only if its second
derivative is nonnegative. Therefore, we take the second derivative
of $\delta\lambda^{2}\left(x\right)$ with respect to $x$, yielding
\begin{equation}
\frac{d^{2}\delta\lambda^{2}\left(x\right)}{dx^{2}}=2\left(\frac{d\delta\lambda\left(x\right)}{dx}\right)^{2}+2\delta\lambda\left(x\right)\frac{d^{2}\delta\lambda\left(x\right)}{dx^{2}}.
\end{equation}
Since
\begin{equation}
\frac{d^{2}\delta\lambda\left(x\right)}{dx^{2}}=\frac{d^{2}\lambda_{\max}\left(x\right)}{dx^{2}}-\frac{d^{2}\lambda_{\min}\left(x\right)}{dx^{2}},
\end{equation}
and it has been proven in Appendix~\ref{sec:AppendixB} that $\lambda_{\max}\left(x\right)$
and $\lambda_{\min}\left(x\right)$ are convex and concave functions,
respectively, we have
\begin{equation}
\frac{d^{2}\delta\lambda\left(x\right)}{dx^{2}}\geq0.
\end{equation}
 Therefore, we obtain
\begin{equation}
\frac{d^{2}\delta\lambda^{2}\left(x\right)}{dx^{2}}\geq0,
\end{equation}
implying that $\delta\lambda^{2}\left(x\right)$ is a convex function.

\section{Maximum spectral width for three-quibt example\label{sec:AppendixD}}

The system Hamiltonian is
\begin{equation}
\hamiS=\sin\varphi\left(\sigma_{x}\otimes\sigma_{x}\otimes I\right)+\cos\varphi\left(I\otimes\sigma_{z}\otimes\sigma_{z}\right).
\end{equation}
Therefore, the derivative of $\hamiS$ gives
\begin{equation}
\pd[\varphi]\hamiS=\cos\varphi\left(\sigma_{x}\otimes\sigma_{x}\otimes I\right)-\sin\varphi\left(I\otimes\sigma_{z}\otimes\sigma_{z}\right).
\end{equation}
For any decoupling operator $\pulsek[j]\in\left\{ \left.\stackrel[i=1]{3}{\otimes}\paulil[l_{i}]\right|l_{i}\in\left\{ 0,x,y,z\right\} \right\} $,
we have
\begin{equation}
\begin{aligned}\pulsek[j][\dagger]\left(\sigma_{x}\otimes\sigma_{x}\otimes I\right)\pulsek[j]= & \eta_{j}\sigma_{x}\otimes\sigma_{x}\otimes I,\\
\pulsek[j][\dagger]\left(I\otimes\sigma_{z}\otimes\sigma_{z}\right)\pulsek[j]= & \xi_{j}I\otimes\sigma_{z}\otimes\sigma_{z},
\end{aligned}
\end{equation}
where $\eta_{j},\xi_{j}\in\left\{ +1,-1\right\} $. The effective
generator is then given by
\begin{equation}
\pd[\varphi]\overline{H}_{\mathrm{S}}\left(\swiseqvec\right)=a\left(\swiseqvec\right)\sigma_{x}\otimes\sigma_{x}\otimes I+b\left(\swiseqvec\right)I\otimes\sigma_{z}\otimes\sigma_{z},
\end{equation}
where $a\left(\swiseqvec\right)=\frac{\cos\varphi}{64}\sum_{j}\swiseq[j]\eta_{j}$
and $b\left(\swiseqvec\right)=-\frac{\sin\varphi}{64}\sum_{j}\swiseq[j]\xi_{j}$.
The spectral width of $\pd[\varphi]\overline{H}_{\mathrm{S}}\left(\swiseqvec\right)$
is
\begin{equation}
w\left(\swiseqvec\right)=2\sqrt{a\left(\swiseqvec\right)^{2}+b\left(\swiseqvec\right)^{2}}.
\end{equation}
Among the $64$ decoupling operators, each of the four possible sign
combinations $\left(\eta_{j},\xi_{j}\right)=\left(+1,+1\right)$,
$\left(\eta_{j},\xi_{j}\right)=\left(+1,-1\right)$, $\left(\eta_{j},\xi_{j}\right)=\left(-1,+1\right)$,
and $\left(\eta_{j},\xi_{j}\right)=\left(-1,-1\right)$ appears $16$
times. Moreover, when $\varphi=\pi/3$, $\sin\varphi>\cos\varphi$.
Therefore, the spectral width is maximized by switching the Hamiltonian
on during all pulse intervals with $\xi_{j}=+1$ or $\xi_{j}=-1$,
which turns out to be
\begin{equation}
w_{\max}=\frac{\sqrt{3}}{2}.
\end{equation}

\end{document}